\documentclass[aps,longbibliography,showpacs,twocolumn,superscriptaddress,amsmath,amssymb,verbatim,floatfix]{revtex4-1}
\usepackage{mhchem}
\usepackage[thinlines]{easytable}
\usepackage{graphicx}
\usepackage{lmodern}
\usepackage{epstopdf}
\usepackage{dcolumn}
\usepackage{booktabs}
\usepackage{siunitx}
\usepackage{bm}
\usepackage{subfigure}
\usepackage{makecell}
\usepackage{amsmath} 
\usepackage{gensymb}
\usepackage{amssymb}
\usepackage[utf8]{inputenc}
\usepackage[T2A]{fontenc}
\usepackage[pdftex,colorlinks=true,citecolor=blue,linkcolor=blue,urlcolor=blue,bookmarks=true]{hyperref}
\usepackage{booktabs}
\usepackage{multirow} 
\usepackage{array} 

\usepackage{color}
\usepackage{textcomp}
\definecolor{red}{rgb}{1,0,0}

\definecolor{blue}{rgb}{0,0,1}

\definecolor{green}{rgb}{0,1,0}

\begin{document}
\preprint{APS}
	
	\title{Magnetic properties of a honeycomb lattice antiferromagnet \ce{Ba8CoTa6O24}}
\author{A. Pradhan}
\affiliation{Department of Physics, Indian Institute of Technology Madras, Chennai, 600036, India}
\author{J. Khatua}
\affiliation{Department of Physics, Sungkyunkwan University, Suwon 16419, Republic of Korea}
\author{Taeyun Kim}
\affiliation{Department of Physics, Sungkyunkwan University, Suwon 16419, Republic of Korea}
\author{Sarah R. Dunsiger}
\affiliation{Centre for Molecular and Materials Science, TRIUMF, Vancouver, British Columbia V6T 2A3, Canada}
\author{Gerald Morris}
\affiliation{Centre for Molecular and Materials Science, TRIUMF, Vancouver, British Columbia V6T 2A3, Canada}
\author{Kwang-Yong Choi}
\affiliation{Department of Physics, Sungkyunkwan University, Suwon 16419, Republic of Korea}

\author{P. Khuntia}
\email{pkhuntia@iitm.ac.in}
\affiliation{Department of Physics, Indian Institute of Technology Madras, Chennai, 600036, India}
\affiliation{
Quantum Centre of Excellence for Diamond and Emergent Materials,
Indian Institute of Technology Madras, Chennai, 600036, India}

\date{\today}
\begin{abstract} 

Honeycomb magnets have attracted considerable interest because their low coordination number and quasi-2D geometry enhance quantum fluctuations, while competing further-neighbor interactions can promote magnetic frustration and suppress long-range magnetic order. 
Herein, we present the crystal structure, magnetization, specific heat, and muon spin relaxation results on the honeycomb lattice antiferromagnet \ce{Ba8CoTa6O24}. The Co$^{2+}$ ions occupy octahedral \ce{CoO6} sites and form a two-dimensional honeycomb network in the crystallographic \(ab\) plane. The high-temperature Curie–Weiss fit yields an effective magnetic moment of 4.94(1) $\mu_B/$Co$^{2+}$, indicating a substantial orbital contribution, whereas the reduction in the effective moment to 3.56(7)  $\mu_B/$Co$^{2+}$ at low-temperatures, suggests a crossover in the magnetic response associated with spin–orbit coupling and crystal-electric-field effects. 
The low-temperature specific heat measurement reveals a weak anomaly at \(T_{\rm N1} \simeq\) 0.79 K followed by a   $\lambda$-type anomaly around $T_{\rm N2}\simeq 0.29$ K, indicative of magnetic phase transitions. Below \(T_{\rm N2}\), the magnetic specific heat follows nearly linear behavior \(C_m\propto T^{1.06}\), which may be associated with unavoidable site disorder in the Co honeycomb lattice. 
Under an applied field of 1 T, the sharp anomaly at 0.29 K is suppressed, and a weak kink appears near 0.10 K, along with a broad Schottky-like maximum around 1.1 K.
Longitudinal field $\mu$SR measurements exhibit incomplete decoupling, and the zero-field relaxation rate, $\lambda_{\rm ZF}$, saturates in the low-temperature regime, suggesting the role of low-energy spin fluctuations persisting down to 2 K. The low-dimensional spin lattice, unavoidable site disorder, and possible competing further-nearest-neighbor exchange interactions may contribute to the suppressed magnetic ordering in this bipartite-lattice antiferromagnet.

\end{abstract}
\maketitle

\section{Introduction}

\begin{figure*}[htbp]
  	\centering
  	\includegraphics[width=0.9\textwidth ]{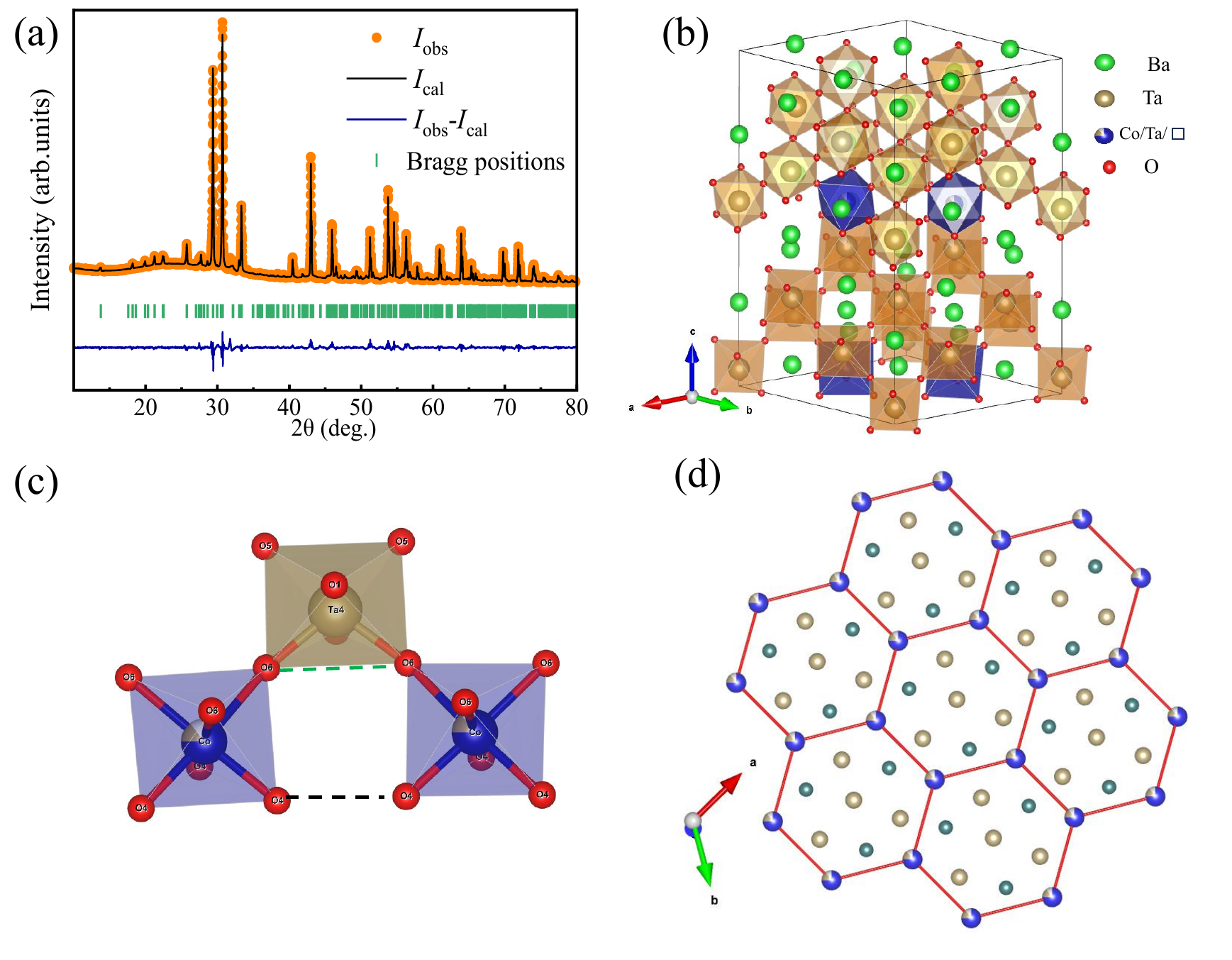}
  	\caption{ (a) The Rietveld refinement of the powder XRD of \ce{Ba8CoTa6O24} recorded at room temperature. The orange circles and black solid line represent the observed and calculated intensities, respectively. The blue line represents their difference, and the green vertical ticks indicate the Bragg positions.  (b) Refined crystal structure of BCTO in the hexagonal $P6_3cm$ space group, depicting the TaO$_6$ framework and the partially occupied octahedral sites shared by Co and Ta.
    (c) Local arrangement of \ce{CoO6} and \ce{TaO6} octahedra illustrating the possible nearest-neighbor magnetic exchange pathways. The associated interatomic distances and bond angles are discussed in the text. (d) The projection of the mixed-site layer onto the crystallographic $ab$ plane, showing the underlying site-diluted magnetic honeycomb Co network.}
    \label{XRD}
  \end{figure*}
Frustrated quantum magnetism has attracted considerable attention in contemporary condensed matter physics owing to the interplay between emergent degrees of freedom, competing exchange interactions, and enhanced quantum fluctuations, which can lead to  exotic  ground state properties. Two-dimensional magnetic systems such as triangular and kagome lattices are the prototypical examples of geometrically frustrated systems where lattice geometry prevents the simultaneous minimization of all exchange interactions. This incompatibility can lead to a macroscopic degeneracy of ground states and suppress or substantially reduce the tendency toward symmetry-breaking long-range order. In the quantum limit, frustration-induced strong quantum fluctuations may stabilize a quantum spin liquid (QSL) phase, which is a highly entangled state that lacks conventional symmetry-breaking long-range magnetic order and hosts fractionalized excitations~\cite{lacroix2011introduction,khatua2023experimental, balents2010spin, arh2022ising, PhysRevB.93.140408,PhysRevB.92.180411,khuntia2020gapless,PhysRevLett.116.107203}.
Such states have garnered significant attention from both fundamental and applied perspectives, as they provide a framework for exploring quantum entanglement, fractionalization, and emergent gauge phenomena in strongly correlated matter~\cite{PhysRevB.96.094432,khuntia2019novel, JENA20271, jaksetivc2026melting,PhysRevMaterials.6.104401, RevModPhys.89.025003}.

Among the two-dimensional magnetic lattices, the honeycomb lattice provides an interesting platform for quantum magnetism because of its low coordination number ($z=3$). 
The honeycomb lattice has attracted renewed interest following Kitaev’s seminal work on an exactly solvable spin-1/2 model with bond-dependent Ising interactions on a honeycomb lattice, which is proposed to host a QSL state with Majorana fermions and $Z_2$ gauge fluxes~\cite{kitaev2006anyons,trebst2022kitaev,motome2020hunting,PhysRevB.107.214430,PhysRevB.110.184402}.
An ideal honeycomb magnet governed solely by nearest-neighbor antiferromagnetic Heisenberg exchange favors conventional Néel order. However, the introduction of further nearest-neighbor interactions generates magnetic frustration, which can destabilize Néel order and may ultimately lead to a variety of unconventional ground states, including spiral order~\cite{PhysRevB.81.214419} and quantum spin liquid phases~\cite{PhysRevB.97.205112, tu2025evidence}.
These considerations assume that every honeycomb site carries a magnetic moment. However, the scenario is different when only a fraction of the sites host magnetic ions, thereby disrupting the exchange-interaction links. As a result, the magnetic ordering is suppressed, as observed in \textcolor{blue}{the} Zn-doped honeycomb magnet~\ce{Na2Co2TeO6}~\cite{PhysRevMaterials.7.014407}.

The layered cobalt niobates illustrate how the partial dilution of the magnetic site suppresses collective long-range antiferromagnetic order. In \ce{Co4Nb2O9}, the Co$^{2+}$ moments form buckled honeycomb layers and exhibit antiferromagnetic order at 27 K. The non-magnetic substitution of Co with Mg lowers the Néel temperature to 19 K in \ce{Co3MgNb2O9} and to 11 K in \ce{Co2Mg2Nb2O9}~\cite{li2018enhancing}. In addition, the Zn-substituted compound \ce{Co3ZnNb2O9} also shows magnetic order at \(T_N \simeq 14\) K, nearly half the value of the parent compound, while the magnitude of the Curie-Weiss temperature falls from 78 K to 70 K ~\cite{2gpw-31rg}. Thus, nonmagnetic Mg/Zn reduces the transition temperature of these honeycomb lattice antiferromagnets. The honeycomb tellurates show that the ordering temperature is sensitive to the configuration of the magnetic ions, even when the Co site is fully occupied. In \ce{Na2Co2TeO6}, the Co moments exhibit magnetic order near 27 K. When water molecules are inserted between the layers, the interlayer spacing increases from 5.61 \AA ~to  6.95 \AA, while the in-plane Co–Co distance changes only slightly, from 3.04 \AA~ to 3.07 \AA. The hydrated compound orders near 17 K ~\cite{PhysRevB.94.214416, nyd3-dt8j}.
Another modification is achieved by replacing interlayer Na ions with Ca ions. The resulting layered compound \ce{CaCo2TeO6} has a different layer stacking, and its \ce{CoO6} octahedra are closer to cubic symmetry. Although the Co honeycomb layers are retained, the ordering temperature falls to about 13 K~\cite{PhysRevB.110.184411}.
Another interesting family of low-dimensional Co-based magnets is eight-layer hexagonal perovskites where the arrangement of magnetic ions provides different magnetic lattice geometries. In \ce{Ba8CoNb6O24}, the Co$^{2+}$ ions form well-separated triangular layers. The zero-field specific heat exhibits a broad maximum around 0.8 K without any signature of long-range magnetic ordering down to 0.06 K~\cite{PhysRevB.95.060412}. In addition, zero-field \(^{93}\)Nb nuclear quadrupole resonance measurements reveal the absence of magnetic ordering down to 0.028 K~\cite{PhysRevMaterials.2.044403}. The increasing substitution of Nb$^{5+}$ by Ta$^{5+}$  in Ba$_8$CoNb$_{6-x}$Ta$_8$O$_{24}$ gives rise to a structural transformation from a shifted \(0\leq x\leq 2\) to a twinned \(3\leq x \leq 6\) hexagonal perovskite structure~\cite{yang2019ba8conb6}. The latter exhibits partial B-site cation and vacancy ordering over octahedral sites. Although the microwave dielectric properties of the tantalate end member \ce{Ba8CoTa6O24} (BCTO) have been reported, its low-temperature magnetic, thermodynamic and microscopic studies via $\mu$SR remain largely unexplored. Unlike the triangular arrangement of Co$^{2+}$ ions in the niobate counterpart, the Co sites in BCTO form well-separated site diluted honeycomb layers. Partial occupation of these sites by magnetic Co$^{2+}$ ions further reduces the magnetic connectivity of the honeycomb lattice.
The honeycomb lattice based magnets provide an interesting platform to investigate the effects of low dimensionality,  magnetic-site dilution and competing exchange interactions on the ground state properties. Understanding how these factors influence magnetic connectivity and the stability of competing phases  is essential for establishing the magnetic properties of this class of materials.\\

In this work, we present the synthesis and crystal structure of \ce{Ba8CoTa6O24}and investigate its magnetic and thermodynamic properties through magnetic susceptibility, specific heat, and muon spin relaxation ($\mu$SR) measurements. The Co$^{2+}$ ions occupy octahedral sites, constituting honeycomb layers in the crystallographic $ab-$plane that are stacked along the $c-$axis. The magnetic dc susceptibility exhibits neither an anomaly nor a discernible bifurcation between the zero-field-cooled and field-cooled curves down to 1.9 K, suggesting the absence of spin-glass behavior above this temperature. The specific heat evidences a $\lambda-$type anomaly around 0.29 K and another weak anomaly at 0.79 K, suggesting the onset of long-range magnetic order. The finite relaxation rate observed in longitudinal fields and the low-temperature plateau of the zero-field relaxation rate $\lambda_{\rm ZF}$ indicate that the fluctuation persists down to 2 K.

\section{Experimental details}

A polycrystalline sample of BCTO was synthesized by a conventional high-temperature solid-state reaction method. Co$_3$O$_4$ (Puratronic, 99.9985\%), Ta$_2$O$_5$ (Alfa Aesar, 99.993\%), and BaCO$_3$ (Alfa Aesar, 99.997\%) were used as the starting reagents. Prior to weighing, BaCO$_3$ was dried at 400~$^\circ$C to remove adsorbed moisture. The stoichiometric amounts of the reagents were thoroughly mixed using an agate mortar and pestle. The mixture was pelletized and calcined at  1350~$^\circ$C, 1400~$^\circ$C, and 1450~$^\circ$C, each for 40~h with intermediate grindings to ensure homogeneity. The final product was then sintered at 1550~$^\circ$C for 24~h.
Room-temperature powder x-ray diffraction data were recorded by using an Aeris PANalytical diffractometer with Cu-K$\alpha$ radiation ($\lambda = 1.5406$~\AA). The obtained diffraction data were analyzed by Rietveld refinement using the FullProf suite to check the crystal structure and phase purity. Magnetic measurements were carried out using the vibrating sample magnetometer (VSM) option of a Physical Property Measurement System (PPMS, Quantum Design, USA) over the temperature range  1.9 K $\leq T \leq 385$~K. In addition, specific heat data were taken using the same PPMS in the temperature range 2 K $\leq T \leq 200$~K to probe the thermodynamic properties of the system. To extend the measurement to the sub-kelvin temperature regime, the specific heat data were recorded using a dilution refrigerator integrated with the PPMS under applied magnetic fields of 0, 1, 3, and 5 T. 
Zero-field (ZF) and longitudinal-field (LF) muon spin relaxation ($\mu$SR) experiments  were carried out on the M20 surface-muon beamline at TRIUMF in Vancouver, Canada. For these measurements, $\sim$0.5~g of powder sample was placed in a Mylar-tape envelope coated with $\sim$50~$\mu$m aluminum and mounted on a copper fork sample stick. The assembly was then inserted into a standard $^4$He flow cryostat, which reached a base temperature of 2~K, and data were collected in the temperature range 2 K $\leq T \leq 100$~K. The resulting spectra were analyzed using the \textsc{MUSRFIT} software package~\cite{SUTER201269}.\\

\section{Results and discussion}
\subsection{Crystal structure}

\begin{table}[htbp]
\caption{The structural parameters of BCTO were obtained
through Rietveld refinement analysis of x-ray diffraction data collected at 300 K.}
\label{Table_1}
\begin{ruledtabular}
\begin{tabular}{ccccccc}
Atom & Site & $x$ & $y$ & $z$ &Occ.  & $U_{iso}$ (\AA$^2$ ) \\[0.1 in]
\hline
Ba1 &$2a$ & 0 & 0 & 0.25&1 & 0.004 \\[0.1 in]
Ba2 &$4b$ & 0.333& 0.666(6) & 0.234(5)&1 & 0.016 \\[0.1 in]
Ba3& $6c$&0.658&0& 0.603&1 &0.004\\[0.1 in]
Ba4& $6c$&0.308(7)&0& 0.880&1&0.018\\[0.1 in]
Ba5&$6c$&0.334&0&0.490&1&0.018\\[0.1 in]
Ta1&$4b$&0.333(3)&0.666(6)&0.424&0.85&0.011\\[0.1 in]
Ta2 & $4b$&0.333(3) &0.666(6)&0.057&0.15&0.011\\[0.1 in]
Co & $4b$&0.333(3) &0.666(6)&0.057&0.75&0.011\\[0.1 in]
Ta3 & $2a$&0 &0&0.051&1&0.011\\[0.1 in]
Ta4 & $6c$&0.332(1)&0&0.678&1&0.011\\[0.1 in]
Ta5 & $6c$&0.658(7)&0&0.803&1&0.011\\[0.1 in]
O1&$6c$&0.501&0&0.238&1&0.016\\[0.1 in]
O2&$6c$&0.190&0.190&0.871&1&0.016\\[0.1 in]
O3&$6c$&0.145&0.145&0.496&1&0.016\\[0.1 in]
O4&$12d$&0.653&0.59&0.497&1&0.016\\[0.1 in]
O5&$12d$&0.334&0.166&0.242&1&0.016\\[0.1 in]
O6&$12d$&0.688&0.174&0.124&1&0.016\\[0.1 in]
O7&$6c$&0.156&0.156&0.121&1&0.016\\[0.1 in]
O8&$12d$&0.490&0.320&0.864&1&0.016\\
\end{tabular}
\end{ruledtabular}
\end{table}

Room-temperature powder X-ray diffraction was used to investigate the phase purity and crystal structure of the polycrystalline BCTO sample. The initial crystallographic parameters were adopted from the related eight-layer hexagonal perovskite Ba$_8$Ta$_6$NiO$_{24}$, which crystallizes in the noncentrosymmetric space group $P6_{3}cm$ (Sp. No. 185) with ordered B-site cations and vacancies~\cite{abakumov1996crystal}. The use of this model is further supported by the structurally related Ba$_8$ZnTa$_6$O$_{24}$ phase~\cite{gao2025neutron,thirumal2005ba8znta6o24} and \ce{Ba8CuNb6O24}~\cite{yin2020shift}. Following the structural model of \ce{Ba8Ta6NiO24} Ni was replaced by Co and  the site occupancies were kept fixed as per the previous report~\cite{abakumov1996crystal}. Rietveld refinement was performed using the FullProf suite, and the corresponding refinement profile is shown in Fig.~\ref{XRD}(a). The refined lattice parameters are  $a$ = $b$ = 10.085(9) \AA, $c$ = 19.050(3) \AA, ~$\alpha=\beta=90\degree$, $\gamma=120\degree$. The refinement reliability factors are $\chi^2 = 7.32$, $R_{\mathrm{wp}} = 13.6\%$, $R_{\mathrm{p}} = 18.0\%$, and $R_{\mathrm{exp}} = 5.04\%$. The atomic positions and site occupancies are given in Table \ref{Table_1}. 
The refined structure shown in Fig.~\ref{XRD}(b), consists of an ordered framework of TaO$_6$ together with another octahedral site that is shared by Co, Ta and vacancies. The nominal magnetic site contains approximately 75$\%$ Co, 15$\%$ Ta, and 10$\%$ cation vacancies. The unavoidable disordered sites form a two-dimensional honeycomb topology in the crystallographic $ab$ plane, with a nearest-neighbor distance of approximately 5.82~\AA. However, only around three-quarters of these sites are occupied by magnetic Co$^{2+}$ ions, while the remaining Ta ions and vacancies provide a nonmagnetic contribution that significantly dilutes the honeycomb network, as depicted in the inset of Fig.~\ref{XRD}(a).
In addition,  neighboring \ce{CoO6} octahedra are well separated and do not share a common oxygen atom, as shown in Fig.~\ref{XRD}(c). Therefore, the nearest neighbor exchange path may be through the intervening \ce{TaO6} octahedra along the Co-O-Ta-O-Co paths. The hybridization of O($2p$) and Ta($5d$) orbitals may facilitate the magnetic exchange interaction between Co$^{2+}$ ions \cite{whangbo2021spin}. Additional exchange pathways  Co-O4$\cdots$O4-Co and Co-O6 $\cdots$O6-Co are also possible. The relevant interatomic distances and bond angles are summarized in Table~\ref{tab:bcto_paths}.

The presence of nonmagnetic Ta$^{5+}$ ions and cation vacancies at the Co-bearing sites interrupts a fraction of the magnetic exchange connections.
As a result, the magnetic lattice becomes spatially nonuniform, with connected Co regions, and weakly linked or isolated Co moments. The exchange interactions are nonuniform across the lattice, making site disorder a vital factor in the low-temperature magnetism of BCTO.
The honeycomb layers are stacked along the crystallographic $c$ axis, with adjacent magnetic planes separated by $\sim$9.52~\AA. This larger interlayer distance compared to the intraplane Co-Co distance is expected to subdue interlayer exchange and geometrically favor quasi-two-dimensional magnetic correlations.
The structure of BCTO differs from that of the related niobate Ba$_8$CoNb$_6$O$_{24}$, which crystallizes in the trigonal $P\bar{3}m1$ space group and consists of well-separated triangular Co layers~\cite{PhysRevB.95.060412, PhysRevMaterials.2.044403}. By contrast, the $P6_3cm$ structure of BCTO, where the Co site makes a honeycomb network, whose magnetic connectivity strongly altered by Co/Ta/vacancy disorder. Thus, BCTO provides an arena for studying how unavoidable static Co/Ta/vacancy occupational disorder and magnetic site dilution alter the magnetic correlations and the low-temperature magnetic responses.

\begin{table}[tb]
\caption{Possible exchange paths between nearest-neighbor Co sites in the $ab$ plane of BCTO ($d_{\rm Co-Co}=5.824$~\AA). Distances and angles are calculated from the average structural model in Table~\ref{Table_1}. All three paths are shown in Fig.~\ref{XRD} (c).}
\label{tab:bcto_paths}
\centering
\footnotesize
\setlength{\tabcolsep}{2pt}
\begin{tabular}{@{}lll@{}}
\hline\hline
Path & Distance (\AA) & Angle ($^\circ$)\\
\hline
Co--O6--Ta4--O6--Co & Co--O6 = 2.146 & $\angle{Co-O6-Ta4}$= 168.8\\
 & Ta4--O6 = 1.956 &$\angle{O6-Ta4-O6}$ = 102.0\\[3pt]
Co--O4$\cdots$O4--Co & Co--O4 = 2.043 & $\angle{Co-O4\cdots O4}$ = 138.2\\
 & O4$\cdots$O4 = 2.778 & \\[3pt]
Co--O6$\cdots$O6--Co & Co--O6 = 2.146 & $\angle{Co-O6\cdots O6}$ = 130.4\\
 & O6$\cdots$O6 = 3.040 & \\
\hline\hline
\end{tabular}
\end{table}

\subsection{Magnetic susceptibility}
\begin{figure*}[htbp]
  	\centering
  	\includegraphics[width=\textwidth]{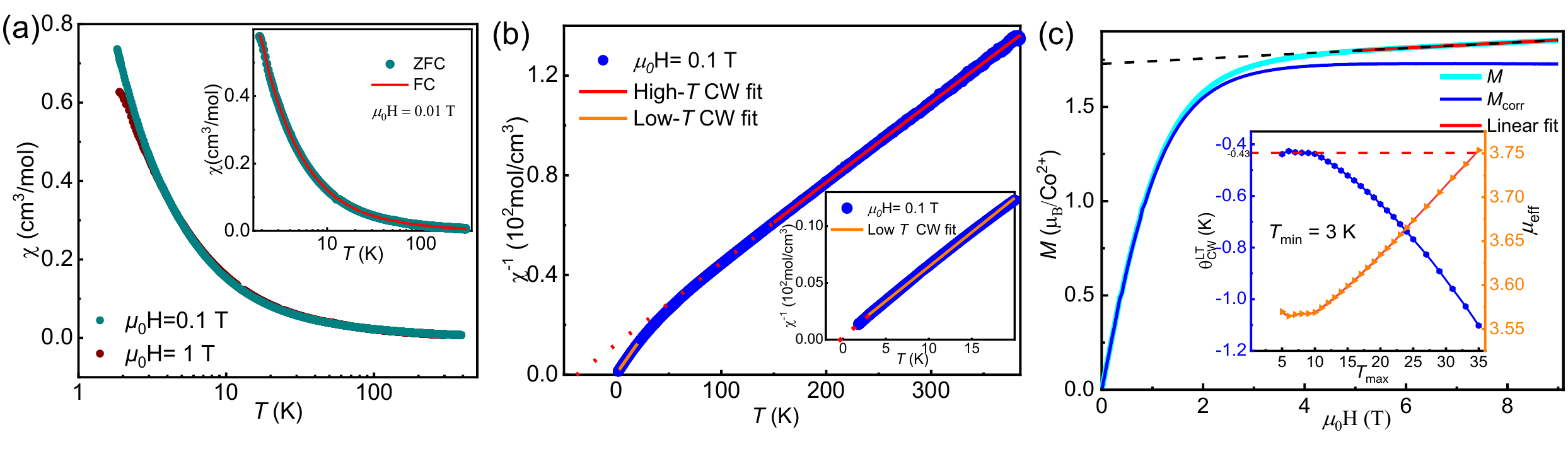}
  	\caption{(a) The temperature dependence of magnetic susceptibility $\chi(T)$ measured under applied fields $\mu_0H = 0.1$ T and 1 T. The inset shows ZFC and FC magnetic DC susceptibility measured at 0.01 T. (b) The inverse DC magnetic susceptibility, $\chi^{-1}(T)$, measured under a field of $\mu_0H = 0.1$~T. The red solid line and orange solid line represent the high-temperature and low-temperature Curie-Weiss fit, respectively. The inset shows an enlarged view of the low-temperature CW fit. (c) The isothermal magnetization $M(H)$ measured at 1.9 K. The corresponding fit lines are discussed in the text. The inset shows the variation of \(\theta^{\rm LT}_{\rm CW}\) (left axis) and \(\mu_{\rm eff}\) (right axis) with the upper fitting limit \(T_{\rm max}\), keeping \(T_{\rm min}=3\) K and \(\chi_0\) fixed at its high-temperature CW value. The horizontal dashed line is \(\theta^{\rm LT}_{\rm CW}=-0.43\) K.} 
    \label{MT}
  \end{figure*}

To probe the magnetic ground state and nature of interactions among the Co$^{2+}$ moments, the temperature-dependent magnetic dc susceptibility $\chi(T)$ and isothermal magnetization data were recorded on the BCTO sample. Figure~\ref{MT}(a) illustrates the  $\chi(T)$  measured under the fields of 0.1 T and 1 T in the range 1.9 K $\leq T \leq$ 385 K. 
The $\chi(T)$ shows no discernible anomaly down to 1.9 K. The two curves demonstrate nearly similar behavior down to 1.9 K. A weak suppression of $\chi(T)$ is observed at low temperatures at  1 T, which may be attributed to field-induced polarization of the Co$^{2+}$ moments. 
The inset of Figure~\ref{MT}(a) represents the $\chi(T)$ measured at 0.01 T in zero field cooled (ZFC) and field cooled (FC) protocols. The overlap between ZFC and FC curves indicates no detectable spin glass-like freezing nature down to 1.9 K.
The nature of dominant magnetic interactions and effective magnetic moments was estimated by fitting the $\chi^{-1}(T)$ in the range 150 K $ \leq  T \leq 385 $ K, using the Curie-Weiss expression $\chi(T) = \chi_0 + \frac{C}{T-\theta_{\mathrm{CW}}},$ where $\chi_0$ accounts for temperature-independent contributions; $C$ is the Curie constant, and $\theta_{\mathrm{CW}}$ is the Curie-Weiss temperature (see Fig.~\ref{MT}(b)). The fit yields $\theta^{HT}_{\mathrm{CW}} = -37.71(4)$~K, $C = 3.05(1)$~cm$^3$K~mol$^{-1}$, and $\chi_0 = 1.17 \times 10^{-4}$~cm$^3$~mol$^{-1}$. 
The estimated core diamagnetic susceptibility using the Pascal table is  $\chi_{\rm dia}=-5.96 \times 10^{-4}$ cm$^3$/mol~\cite{bain2008diamagnetic} . 
The negative value of $\theta_{\rm CW}$ indicates antiferromagnetic interactions among the Co$^{2+}$ moments. However, the thermal population of excited crystal electric field levels of Co$^{2+}$ can influence the high-temperature magnetic susceptibility. Consequently, the magnitude of \(\theta^{HT}_{CW}\) may not directly reflect the strength of dominant magnetic exchange interactions~\cite{gao2026magnetic}.
The effective magnetic moment was  calculated by using $\mu_{\mathrm{eff}} = \sqrt{8C}\,\mu_{\mathrm{B}}$, and is found to be $4.94 (1)~\mu_{\mathrm{B}}$/Co$^{2+}$.  
The enhanced value of $\mu_{\mathrm{eff}}$, compared with the spin-only value of $3.87~\mu_{\mathrm{B}}$ expected for high-spin Co$^{2+}$ ($3d^7,~S = 3/2$), suggests a significant orbital contribution to the magnetic moments.
The $\chi^{-1}(T)$ exhibits a clear change in slope around 50 K, which indicates thermal depopulation of excited spin–orbit-split crystal-electric-field states of Co$^{2+}$ ions.
To further investigate the low-temperature magnetic response, we analyzed $\chi^{-1}(T)$ using the CW expression, keeping $\chi_0$ fixed at $1.17\times10^{-4}$ cm$^3$ mol$^{-1}$, as obtained from the high-temperature CW fit. To examine the stability of the fitting parameters, the lower limit was fixed at $T_{\rm min}=3$ K, while the upper limit ($T_{\rm max}$) was varied from 5 to 35 K. As shown in the inset of Fig.~\ref{MT}(c), both $\theta_{\rm CW}$ and $\mu_{\rm eff}$ become nearly constant to the choice of $T_{\rm max}$ below 8 K~\cite{arh2022ising}. The low-temperature CW fit [inset of Fig.~\ref{MT}(b)] yields $\theta_{\rm CW}^{\rm LT}=-0.43(2)$ K and $\mu_{\rm eff}^{\rm LT}\simeq3.56(7)\,\mu_{\rm B}$/Co$^{2+}$. The small negative value of $\theta_{\rm CW}^{\rm LT}$ suggests weak net antiferromagnetic interactions among the Co$^{2+}$ moments. The reduction in $\mu_{\rm eff}$ from 4.94(1) $\mu_{\rm B}$/Co$^{2+}$ at high temperatures to $\sim$3.57 $\mu_{\rm B}$/Co$^{2+}$  at low temperatures suggests a crossover in the magnetic response of Co$^{2+}$ ions.

Figure~\ref{MT}(c) shows the isothermal magnetization measured at 1.9~K up to 9~T. The magnetization rises rapidly at low fields while retaining a weak field dependence at higher field. At 9~T, $M$ reaches about $1.85(2)~\mu_{\mathrm{B}}$/Co$^{2+}$, but a small positive slope is still present, indicating that the magnetization is not fully saturated within the measured field range. 
The $M(H)$ data between 5 and 9~T were fitted using
$ M(H)=M_{0}+\chi_{\mathrm{VV}}H$, where $M_0$ and $\chi_{VV}$ respectively represent saturated magnetization and Van Vleck contribution.
The fit gives $M_{0}=1.72(8)~\mu_{\mathrm{B}}$/Co$^{2+}$ and $\chi_{\mathrm{VV}}=1.39\times10^{-2}~\mu_{\mathrm{B}}$/T/Co$^{2+}$ ($\sim7.76\times10^{-3}$~cm$^{3}$/mol). Assuming effective \(J_{\mathrm{eff}}=1/2\), the \(g\) factor is estimated to be \(3.44(16)\) using the relation \(M_0=gJ_{\mathrm{eff}}\mu_B\).
A finite Van Vleck contribution of this magnitude is commonly observed in octahedrally coordinated Co$^{2+}$ compounds and originates from the field-induced mixing of excited crystal-field/spin-orbit states~\cite{PhysRevLett.108.057205, PhysRevB.90.014403, PhysRevB.110.144431}. The obtained value of $\chi_{VV}$ from the high-temperature CW fit ($ \chi_{VV}=\chi_0-\chi_{\rm dia}=7.13\times10^{-4}$ cm$^3$/mol) and the magnetic isotherm curve at 1.9 K differ by an order of magnitude; this is because the latter case may contain both Van Vleck contribution and residual spin responses.
Since the magnetization does not show complete saturation up to 9~T, a small additional contribution from incompletely polarized or defect-associated Co$^{2+}$ moments may also be present.
Similar differences between the temperature-independent susceptibility extracted from the high-temperature Curie–Weiss analysis and the high-field magnetization have also been reported in  \ce{Na2SrCo(VO4)2} ~\cite{gao2026magnetic}.
The magnetization obtained after subtracting the linear term $\chi_{\mathrm{VV}}H$, denoted by $M_{\mathrm{corr}}$, is also shown in Fig.~\ref{MT}(c).

\subsection{Specific heat} 

\begin{figure*}[htbp]
  	\centering
  	\includegraphics[width=\textwidth]{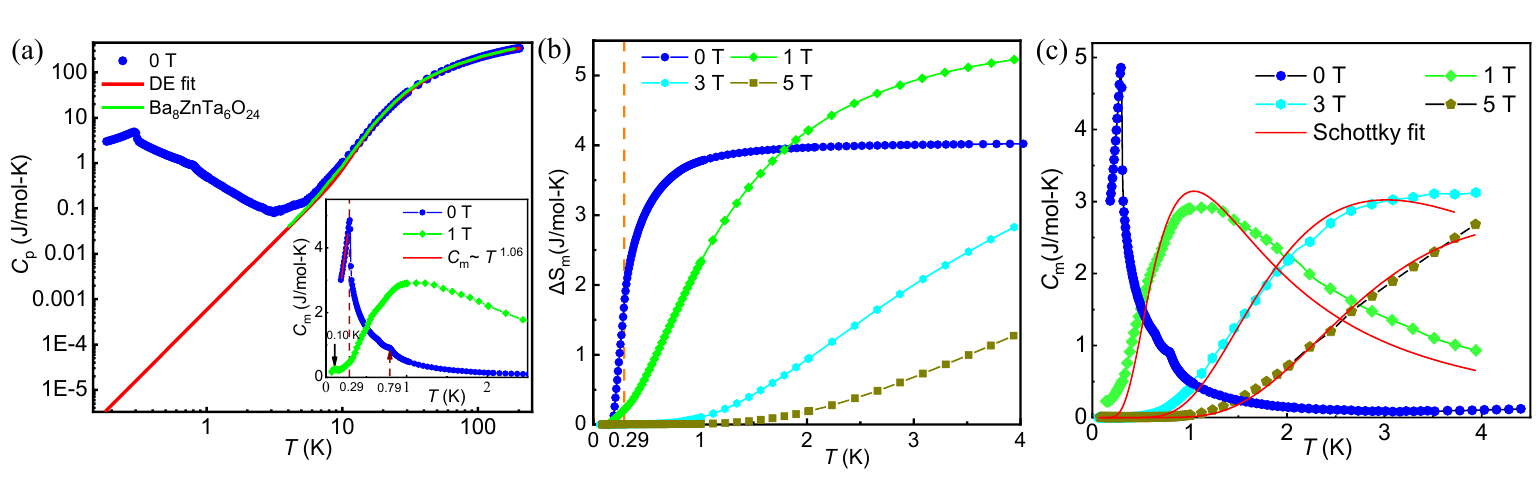}
  	\caption{(a) Temperature dependence of specific heat measured in zero field, and the solid red line represents Debye-Einstein (DE) fit while the solid green line is the digitized specific heat data of the nonmagnetic analog \ce{Ba8ZnTa6O24} adapted from ref.\cite{PhysRevB.95.060412}. The inset shows the temperature dependence of magnetic specific heat recorded at 0 T and 1 T. The red solid line represents the power-law fit \(C_m\propto T^{1.06}\) below 0.29 K. A weak anomaly is observed near 0.10 K at 1 T. (b) Temperature dependence of change in magnetic entropy at several applied magnetic fields. The vertical dashed line marks the zero-field transition temperature of 0.29 K. (c) Temperature dependence of specific heat at several fields with Schottky fit.}
    \label{HC}
  \end{figure*}

Specific heat measurement is a powerful thermodynamic probe for investigating low-energy magnetic excitations, magnetic phase transitions, and the nature of spin correlations in the ground state of frustrated magnetic systems~\cite{khuntia2019novel}. To gain insights into the ground-state properties of BCTO, we performed temperature-dependent specific heat measurements in zero magnetic field down to 183 mK. Figure~\ref{HC}(a) depicts the $T$- dependent specific heat $C_p(T)$ down to 183 mK.  
Upon cooling, a weak kink is observed around $T_{\rm N1}\simeq$ 0.79 K followed by a pronounced $\lambda-$type anomaly around $T_{\rm N2}\simeq$ 0.29 K. The $\lambda-$type anomaly suggests the onset of long-range magnetic order. Upon applying a magnetic field of 1 T, the pronounced \(\lambda\)-type anomaly observed at \(T_{\rm N2}\simeq0.29\) K is strongly suppressed, and a weak anomaly appears around 0.10 K [inset of Fig.\ref{HC}(a)]. The apparent shift of the anomaly towards lower temperatures may reflect field-induced suppression of antiferromagnetic order in BCTO. The related niobate \ce{Ba8CoNb6O24} exhibits a broad maximum in the magnetic specific heat around 0.8 K without any evidence of long-range magnetic ordering down to 0.06 K~\cite{PhysRevB.95.060412}. On the other hand, successive magnetic transitions have been reported in several Co-based antiferromagnets, including \ce{Ba3CoNb2O9}, and \ce{Sr3CoTa2O9}~\cite{PhysRevB.107.174419, PhysRevB.90.014403}. 
The measured specific heat \(C_p(T)\) contains contributions from lattice vibrations, magnetic excitations, thermal population of excited crystal electric field (CEF) levels, and nuclear hyperfine interactions. The electronic contribution is expected to be negligible owing to the insulating nature. At elevated temperatures, the specific heat is predominantly governed by lattice vibrations, while the nuclear contribution is negligible. Although thermally populated excited CEF levels may contribute at intermediate temperatures, their contribution is expected to be relatively small compared with the lattice specific heat. Therefore, to estimate and subtract the phonon background, the high-temperature $C_p(T)$ data in the range 20 K $\leq T\leq$ 200 K, were fitted with Debye-Einstein (DE) model consisting of one Debye term and three Einstein terms, as given by the equation
\begin{equation}
\begin{split}
C_{\mathrm{latt}}(T)=&\ C_D\left[9R\left(\frac{T}{\theta_D}\right)^3\int_0^{\theta_D/T}\frac{x^4 e^x}{(e^x-1)^2}\,dx\right] \\
&+
\sum_{i=1}^{3}C_{E_i}\left[3R\left(\frac{\theta_{E_i}}{T}\right)^2\frac{e^{\theta_{E_i}/T}}{\left(e^{\theta_{E_i}/T}-1\right)^2}\right]
\end{split}
\end{equation}
where $x=\frac{\hbar\omega}{k_B T}$, $\theta_D$ and $C_D$ are the Debye temperature and weight coefficients attributed to the acoustic phonon modes, $\theta_{E_i}$ and $C_{E_i}$ are the Einstein temperatures and weight coefficients that represent the optical phonon modes, and R is the universal gas constant.
The Debye contribution describes the acoustic phonon modes, which are dominant at low temperatures, while the Einstein terms approximate the optical phonon branches by treating them as harmonic modes with characteristic Einstein temperatures. Thus, the combined Debye-Einstein model provides an effective description of the lattice-specific heat over a broad temperature range.
The best fit [see solid red line in Fig.\ref{HC} (a)] is obtained in the temperature range, 20 K $\leq T\leq 200$ K, then extrapolated to lower temperatures,  and the fitting parameters are as follows: $C_D=1$ and $\theta_D=121(14)$ K,  $C_{E1}=9, ~\theta_{E1}=128(2)~\rm K$,   $C_{E2}=15, ~\theta_{E2}=300(1)$ K, and  $C_{E3}=14, ~\theta_{E3}=730(2)$ K.
The weighting coefficients were constrained such that $C_D+\sum_{i=1}^{4}C_{E_i}=39$, which corresponds to the total number of atoms per formula unit in BCTO. This constraint ensures that the lattice specific heat approaches the Dulong–Petit limit of 3NR at sufficiently high temperatures. The Debye weight factor was fixed $C_D=1$ accounting for the three acoustic phonon modes, and  the rest ($3N-3=114$) optical phonon modes are represented by four groups of Einstein modes.
For comparison, we also include the reported specific heat data of non-magnetic analog \ce{Ba8ZnTa6O24}, adapted from \cite{PhysRevB.95.060412} and scaled with a factor of 1.36 to match the measured \(C_p(T)\) of BCTO in the phonon-dominated temperature range.  The scaled reference shows a temperature dependence similar to that obtained from the DE analysis as shown in Fig.\ref{HC}(a).
The magnetic contribution to specific heat, $C_{\mathrm{m}}$, was obtained by subtracting the phonon contribution from the total specific heat, as shown in the inset of Fig.~\ref{HC}(a).
Below the transition temperature, $C_m(T)$ follows  a power law $C_{\mathrm{m}} \propto T^{\alpha}$ (inset of Fig.~\ref{HC}(a)), yielding $\alpha\simeq1.06 (2)$, which differs from \(T^2\) and \(T^3\) behavior expected for conventional magnetic excitations in 2D and 3D AFMs, respectively~\cite{blundell2001magnetism}. Such behavior possibly indicating contributions from quasi 2D honeycomb structure and partial site dilution-induced low-energy excitation in 2D antiferromagnets~\cite{PhysRevB.65.104407,2gpw-31rg}. 
The magnetic entropy change, $\Delta S_m$, was estimated by using  $\Delta S_m=\int \frac{C_m}{T}\cdot dT$. As shown in Fig.~\ref{HC}(b), $\Delta S_m$ recovers nearly $4$~J~mol$^{-1}$K$^{-1}$, which is substantially smaller than the spin-only entropy \(R\ln4=11.53\) Jmol$^{-1}$K$^{-1}$ expected for the Co$^{2+}(S=3/2)$ ion. The significant reduction in entropy may be due to the following reasons: firstly, a finite contribution may expect to release below the measured temperature, secondly, the observed \(\Delta S_m\) at $T_{\rm N2}$ is 1.79 \( ~\mathrm{J~mol^{-1}K^{-1}}\) that is $\sim$16~\% of R\(ln4\)  which indicates a substantial amount of entropy is released at high temperatures owing to the onset of short-range spin correlations above $T_{\rm N1}$ ~\cite{PhysRevB.88.174415}. Upon applying a magnetic field of 1 T, the entropy release shifts towards higher temperatures, and \(\Delta S_m\) reaches approximately 5.38 J~mol$^{-1}$K$^{-1}$ near 4 K. With further increases in magnetic field to 3 and 5 T, the entropy recovered within the measured temperature range decreases considerably. This behavior is consistent with the progressive shift of the Schottky anomaly towards higher temperatures due to the increasing Zeeman energy separation, leaving a substantial fraction of the magnetic entropy beyond the upper limit of measurements.

Upon applying a magnetic field of 1 T, the magnetic transition observed at 0.29 K is suppressed, and a broad maximum appears at $\sim$1.1 K.
The position of the broad maximum shifts toward higher temperatures with increasing field, which is a characteristic of the Schottky anomaly arising from the Zeeman splitting of low-lying magnetic levels.
In BCTO, the Co/Ta/vacancy disorder can disrupt the connectivity between Co honeycomb network and produce weakly coupled or defect-associated Co$^2+$ moments.
We analyzed this broad feature using a two-level Schottky model to estimate energy separation \(\Delta\) ~\cite{gopal2012specific}, i.e., 
\begin{equation}
C_{\mathrm{Sch}} =
nR
\left(\frac{\Delta}{k_{\mathrm{B}}T}\right)^2
\frac{\exp\left(\frac{\Delta}{k_{\mathrm{B}}T}\right)}
{\left[1+\exp\left(\frac{\Delta}{k_{\mathrm{B}}T}\right)\right]^2},
\end{equation}
where $n$, $R$, $\Delta$, and $k_{\mathrm{B}}$ represent the fraction of Co$^{2+}$ spins contributing to the Schottky anomaly, the universal gas constant, the energy gap between the ground and excited states, and the Boltzmann constant, respectively. In Fig.~\ref{HC}(c), the solid red curves illustrate the two-level Schottky fits, which describe the field-dependent magnetic specific heat data reasonably well.
The extracted energy gap increases nearly linearly with magnetic field consistent with Zeeman-like splitting, as presented in the inset of Fig.~\ref{HC}(c). Using $\Delta/k_{\mathrm{B}} = \Delta_0/k_B + g(\mu_{\mathrm{B}}/k_{\mathrm{B}})\mu_0H$, the slope of the $\Delta/k_B$ versus $\mu_0H$ plot yields  $\Delta_0/k_B=0.40$ K. 

\subsection{Muon spin relaxation}
\begin{figure*}[htbp]
  	\centering
  	\includegraphics[width=\textwidth]{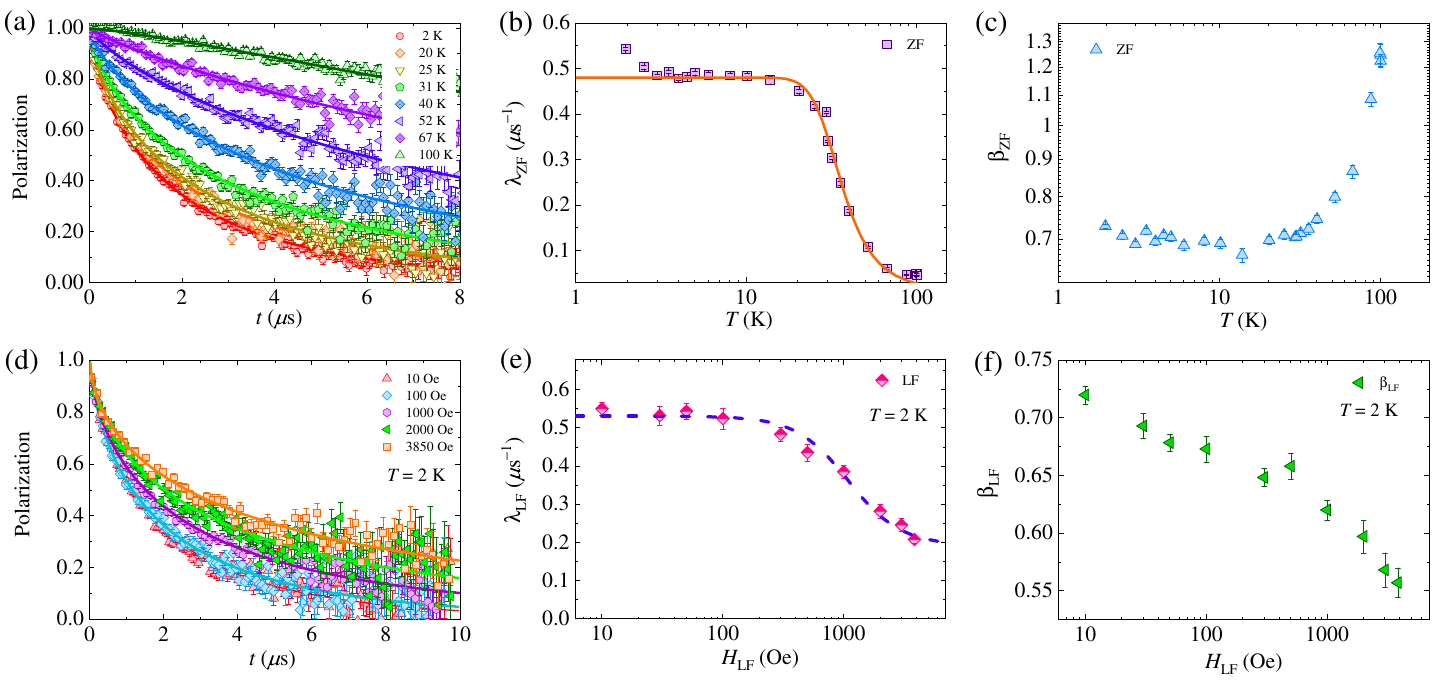}
  	\caption{\label{ZF}(a) Time evolution of muon spin polarization in zero-field (ZF) at several temperatures. (b) ZF muon spin relaxation rate   as a function of temperature.  The solid orange line represents the fit to the thermally activated behaviour as described in the text.  (c) Temperature dependence of the compressed exponent in ZF. (d)  Muon spin polarization in several longitudinal fields (LFs) at 2 K.  (e) LF dependence of  muon spin relaxation rate where the dashed line represents the Redfield fit. (f) LF dependence of the compressed exponent.}
  \end{figure*} 

To investigate the magnetism and low-energy spin dynamics of BCTO, $\mu$SR measurements were performed down to 2~K. Representative ZF spectra are shown in Fig.~\ref{ZF}(a). The muon spin polarization exhibits a smooth monotonic decay over the entire temperature range without any coherent oscillations or a noticeable loss of initial asymmetry. This behavior indicates the absence of static long-range magnetic order on the $\mu$SR timescale above 2~K and reflects the presence of fluctuating local magnetic fields at the muon stopping site.\\
The ZF spectra are well described by a compressed exponential relaxation function~\cite{PhysRevB.85.014422}
$P_{\rm ZF}^{}(t) = \exp\!\left[-(\lambda_{\rm ZF} t)^{\beta_{\rm ZF}}\right]$,
where $\lambda_{\rm ZF}$ is the muon spin relaxation rate and $\beta_{\rm ZF}$ is the compressed exponent reflecting a distribution of local relaxation channels.
The temperature dependence of $\lambda_{\rm ZF}$ extracted from the fits is shown in Fig.~\ref{ZF}(b). Upon lowering the temperature, $\lambda_{\rm ZF}$ increases significantly below $\sim 70$~K and becomes nearly temperature-independent below $\sim 20$~K, with only a weak upturn at the lowest temperatures. On the other hand, the compressed exponent $\beta_{\rm ZF}$ (Fig.~\ref{ZF}(c)) decreases from $\sim 1.3$ at 100~K to $\sim 0.7$ below 20~K, indicating a crossover from a relatively homogeneous relaxation at high temperatures to a broadened distribution of relaxation rates in the low-temperature regime.\\

The high-temperature relaxation rate ($T> 20 $ K) is well captured by a phenomenological expression for an Orbach-type relaxation process,
\begin{equation}
\lambda_{\rm ZF}^{-1}(T) = \lambda^{-1}_{0} + a\exp\Bigl[ - E_{\rm A} / (k_{\mathrm{B}}T) \Bigr],
\end{equation}
which describes spin relaxation mediated by thermally activated transitions to an excited crystal-field level separated by an energy gap $E_{\rm A}$ = 162 K with $\lambda_{0}$
and $a$ being temperature-independent constants.  The nearly constant value of $\lambda_{\rm ZF}$ at low temperatures is attributed to fluctuations within the crystal-field magnetic ground-state manifold , consistent with an effective $J_{\rm eff} = 1/2$ state of Co$^{2+}$. The slight upturn of $\lambda_{\rm ZF}$ below $\sim$ 3 K may reflect the buildup of spin correlations characteristic of a weakly interacting spin system. Access to the spin dynamics below 2 K would be desirable, however, it was not feasible due to experimental limitations associated with facility upgrades at TRIUMF.
\\

To further probe the dynamic nature of local moments even at 2 K, LF-$\mu$SR measurements were carried out at 2~K, as shown in Fig.~\ref{ZF}(d). For a purely static local field distribution, the observed relaxation rate $\lambda_{\rm LF}(2~\mathrm{K}) = 0.55~\mu\mathrm{s}^{-1}$ corresponds to an internal field of $\sim 6.5$~Oe, implying that decoupling should occur in fields on the order of $\sim 10\,\lambda_{\rm ZF}(2~ \mathrm{K})/\gamma_{\mu} \approx 70$~Oe, where $\gamma_{\mu} = 2\pi \times 135.5~\mathrm{MHz/T}$ is the muon gyromagnetic ratio. However, the muon polarization recovers only gradually even up to 3850~Oe, consistent with fluctuating local fields within the Redfield model at 2 K.\\ 

The LF spectra were analyzed using
$P_{\rm LF}^{}(t) = \exp\!\left[-(\lambda_{\rm LF} t)^{\beta_{\rm LF}}\right],
$
and the extracted $\lambda_{\rm LF}(H_{\rm LF})$ values are shown in Fig.~\ref{ZF}(e). The field dependence of $\lambda_{\rm LF}$ is well described by the Redfield model~\cite{PhysRevB.20.850},
\begin{equation}
\lambda_{\rm LF}(H_{\rm LF}) =
\frac{2\gamma_{\mu}^{2} B_{\rm loc}^{2} \nu_{e}}
{\gamma_{\mu}^{2} H_{\rm LF}^{2} + \nu_{e}^{2}}
+ \lambda_{0D}^{\rm LF},
\end{equation}
where $B_{\rm loc}$ is the width of the fluctuating local field distribution, $\nu_{e}$ is the electronic spin fluctuation frequency, and $\lambda_{0D}^{\rm LF}$ represents a phenomenological field-independent residual term. The fit reproduces the data well, yielding $\nu_{e} \approx 93~\mathrm{MHz}$ and $B_{\rm loc} \approx 47~\mathrm{Oe}$, with $\gamma_{\mu} B_{\rm loc} \tau_{c} \ll 1$, where $\tau_{c} = 1/\nu_{e}$ is the correlation time. This indicates that the fluctuations of the local fields at the muon site are in the motionally narrowed regime. Whereas the simple decoupling of a broad local field distribution typically drives ($\beta_{\rm LF}$) upward~\cite{PhysRevLett.122.167202}, the observed downward trend of ($\beta_{\rm LF}$) with increasing LF (Fig.~\ref{ZF}(f)) possibly points to multichannel dynamics. In this scenario,  the Redfield-dispersive contribution is progressively suppressed while localized low-energy fluctuations remain active.

\subsection{Discussion}
\begin{table*}[htb]
\caption{The comparison of Co-layer geometry and magnetic transition temperatures of BCTO and some selected Co-based honeycomb magnets. \(d_{ab}\) is the intralayer distance between Co ions and \(d_\perp\) is the interlayer distance between two layers. \(T_{\mathrm{mag}}\) denotes the magnetic transition temperature.}
\label{Table_2}
\begin{ruledtabular}
\begin{tabular}{ccccccc}
Compound &Space group  &$d_{ab}$(\AA)&$d_{\perp}$(\AA) & $d_{\perp}/d_{ab}$&$T_\mathrm{mag}$ (K) & [ref.] \\[0.1 in]
\hline\\

\ce{Na2Co2TeO6}& $P6_3 22$ (182)&3.04& 5.61&1.84&26.5&\cite{PhysRevB.94.214416}\\[0.1 in]

\ce{Na2Co2TeO6.2.4H2O}& $P6_3/mcm$ (193)&3.07&6.95&2.26&17.2&\cite{nyd3-dt8j}\\[0.1 in]

\ce{CaCo2TeO6}& $R\bar{3}$ (148)&3.02&5.41 &1.79&13&\cite{PhysRevB.110.184411}\\[0.1 in]

\ce{BaCo2(AsO4)2}& $R\bar{3}$ (148)&2.89 &7.83&2.71&5.4&\cite{zhong2020weak}\\[0.1 in]

$\mathbf{Ba_{8}CoTa_{6}O_{24}}$ &$\mathbf{P6_{3}cm~(185)}$ &$\mathbf{5.82}$ &$\mathbf{9.52}$&$\mathbf{1.64}$&$\mathbf{0.79~ and ~0.29 }$&$\mathbf{This~work}$
\end{tabular}
\end{ruledtabular}
\end{table*}

\begin{table*}[htb]
\caption{Comparison of the magnetic parameters of BCTO and selected layered Co-based magnets. \(\theta_{\mathrm{CW}}^{\mathrm{HT}}\) and \(\mu_{\mathrm{eff}}^{\mathrm{HT}}\) denote the Curie–Weiss temperature and effective magnetic moment obtained from high-temperature susceptibility fits, respectively. Effective magnetic moments are expressed per Co ion. \(T_{\mathrm{mag}}\) denotes the magnetic transition temperature or the temperature of the specific heat anomaly.}
\label{Table_3}
\begin{ruledtabular}
\begin{tabular}{ccccccc}
\textbf{Compound} &Space group  & $\theta^{HT}_{\rm CW}~(\mathrm{K})$&$\mu^{HT}_{\rm eff}(\mu_{\rm B})$ & $T_{\rm mag} (K)$& Magnetic ground state & [Ref.] \\[0.1 in]
\hline\\

\ce{Co4Ta2O9}& $P\bar{3}c1$ (165)&$-56.8$&5.36 &20.5&canted AFM &\cite{PhysRevB.94.094427}\\[0.1 in]

\ce{Na2Co2TeO6}& $P6_3 22$ (182)&$-23.3$& 5.64&26.5&zigzag AFM &\cite{PhysRevB.94.214416}\\[0.1 in]


\ce{BaCo2(AsO4)2}& $R\bar{3}$ (148)&$-167(H||c)$ &5.91&5.4 &AFM &\cite{zhong2020weak}\\[0.1 in]

\ce{Na3Co2SbO6}& $C2/m$ (12)&$-10$&4.60& 6.7&AFM &\cite{stratan2019synthesis}\\[0.1 in]

\ce{K2Co2TeO6}& $P6_3/mcm(193)$&$-156(H||c)$ &5.73& 12.3 and 4.1 &AFM &\cite{PhysRevB.108.174432}\\[0.1 in]

\ce{Ba8CoNb6O24}& $P\bar{3}m1 (164)$&$-25.2$ &5.01&-&No LRO down to 0.028 K &\cite{PhysRevB.95.060412, PhysRevMaterials.2.044403}\\[0.1 in]

$\mathbf{Ba_{8}CoTa_{6}O_{24}}$ &$\mathbf{P6_{3}cm}$ \textbf{(185)} &$\mathbf{-37.71}$ &$\mathbf{4.94}$&$\mathbf{0.79}$ and $\mathbf{0.29}$&$\mathbf{AFM}$&$\mathbf{This~work}$
\end{tabular}
\end{ruledtabular}
\end{table*}

In BCTO, the Co-bearing sites make a honeycomb spin lattice in the \(ab-\)plane. Rietveld refinement reveals that the \(4b\) site contains 75\%  Co, which is more than the percolation threshold of $\sim$69\%, for an ideal honeycomb lattice~\cite{PhysRevE.60.275}. Thus, a connected Co network is expected to extend across the layer, although nonmagnetic Ta$^{5+}$ ions and cation vacancies interrupt some nearest-neighbor Co–Co exchange paths. Assuming random site occupation, the average number of magnetic nearest neighbors per Co$^{2+}$ ion decreases from three to 2.25. Such a reduced connectivity may influence the onset of collective magnetic order. For instance, a recent report on a buckled honeycomb magnet \ce{Co3ZnNb2O9} shows that replacing one quarter of Co with Zn reduces the magnetic ordering temperature from 27.4 K to 14 K while the magnitude of the Curie-Weiss temperature changes by only about 10 \%. Their result implies that the dilution can significantly affect the collective order even when the high-temperature magnetic response changes relatively little~\cite{2gpw-31rg}.
Table \ref{Table_2} shows some of the selected Co-based honeycomb magnets; BCTO possesses larger in-plane Co-Co separation and the smallest ratio of interlayer to in-plane spacing among the listed honeycomb magnets. The magnetic anomalies in BCTO occur at considerably lower temperatures. This comparison suggests that the relative layer separation alone cannot account for the low ordering temperature of BCTO. The large in-plane separation between Co ions, together with the reduced magnetic connectivity arising from partial Co occupation, may contribute to the suppression of magnetic order.
A comparison can be made with the related niobate \ce{Ba8CoNb6O24}. Despite nearly identical in-plane Co–Co separations of 5.79 \AA~ and 5.82 \AA~ in the \ce{Ba8CoNb6O24} and BCTO, respectively, their low-temperature magnetic behavior differs considerably. The interlayer separation in BCTO is nearly half that of its niobate counterpart but the substitution of Nb$^{5+}$ by Ta$^{5+}$ also changes the lattice geometry, the connectivity between magnetic ions and the exchange pathways (shown in Table \ref{tab:bcto_paths}). Therefore, these differences must be considered in understanding the contrasting magnetic behavior of the two compounds.

In BCTO, the magnitude of the low-temperature Curie–Weiss temperature, \(|\theta_{\mathrm{CW}}^{\mathrm{LT}}| \simeq 0.43(2)\) K, is smaller than the observed magnetic ordering temperature \(T_{N1}\simeq 0.79\) K. A similar observation has been reported in the honeycomb antiferromagnet \ce{CaCo2TeO6}, where the ordering temperature of 13 K exceeds the magnitude of the Weiss temperature of 4.8 K obtained from the high temperature susceptibility~\cite{PhysRevB.110.184411}. This behavior has been attributed to the coexistence of comparable ferromagnetic and antiferromagnetic couplings. In the molecular field approximation, the $\theta_{CW}$ reflects the algebraic sum of exchange interactions expressed as ~\cite{PhysRevB.91.064427}.

\begin{equation}
\theta_{\mathrm{CW}} =
-\frac{S(S+1)}{3k_B}\sum_i z_i J_i,
\end{equation}
where $J_i$  is the exchange interaction between a reference spin and its $i$th nearest neighbors, and $z_i$ is the corresponding coordination number. The possible coexistence of ferromagnetic and antiferromagnetic interactions may account for the small negative Curie-Weiss temperature in BCTO.
The gradual change in the slope of \(\chi^{-1}(T)\) around 50 K [Fig. \ref{MT}(b)] occurs within the temperature range over which the muon spin relaxation exhibits a pronounced temperature dependence. The reduction in the effective magnetic moment from \(4.94(1)\,\mu_B\) at high temperatures to \(3.48(2)\,\mu_B\) at low temperatures may reflect the gradual thermal depopulation of excited spin–orbit-split crystal-electric-field states of Co$^{2+}$ ions. The ZF-$\mu$SR relaxation rate increases upon cooling below approximately 70 K and becomes nearly $T$-independent below 20 K [Fig.\ref{ZF}(b)]. The behavior of the relaxation rate above 20 K, with an activation energy of \(E_A/k_B\simeq162\) K, is consistent with an Orbach-type relaxation process involving excited magnetic levels. These observations suggest a broad crossover towards a low-temperature regime where the magnetic response is predominantly governed by the lowest-lying magnetic states of Co$^{2+}$ ions.
The exponent $\beta_{\mathrm{ZF}}$ decreases from approximately 1.3 at 100 K to 0.7 below 20 K, indicating a crossover from compressed-exponential to stretched exponential relaxation. The decrease in $\beta_{\mathrm{ZF}}$ below unity suggests a distribution of local relaxation rates~\cite{PhysRevB.74.184430}, consistent with inhomogeneous spin dynamics, as also observed in the disordered spinel \ce{CoAl2O4}~\cite{PhysRevB.91.144419}. In BCTO, such inhomogeneity may arise from the different local magnetic environments associated with occupational disorder.

The specific heat shows anomalies at 0.79 K and 0.29 K, which lie below the temperature range covered by \(\chi(T)\) and \(\mu\)SR. Upon the application of a field of 1 T, this anomaly is suppressed and a weak kink appears at 0.10 K, suggesting the field-induced suppression of \(T_{\rm N2}\);  a broad maximum appears around 1.1 K. The effect of a 1 T field connects the magnetization and specific heat results. In the magnetic isotherm at 1.9 K, the magnetization at 1 T already reaches about 60\% of its value at 9 T. Also, from \(\chi(T)\) (Fig.\ref{MT} (a)), it is clear that the moments are polarized by the applied field of 1 T. Therefore, these measurements show that the applied field substantially modifies the magnetization and shifts the broad specific heat maximum to higher temperatures. Below 0.29 K, the magnetic specific heat follows \(C_m\propto T^{1.06}\), which differs from the \(T^3\) behavior anticipated for linearly dispersing magnons in 3D antiferromagnets. A similar non-trivial power-law behavior of magnetic specific heat, \(C_m\propto T^{1.45}\) below the magnetic transition temperature has been observed  in the disordered buckled honeycomb magnet \(\mathrm{Co_3ZnNb_2O_9}\)~\cite{2gpw-31rg}. In the spinel \(\mathrm{Co_{1-x}Zn_xAl_2O_4}\), the observed exponent value decreases from 2.33 to 1.9 when 10\% of the Co was replaced by Zn~\cite{PhysRevB.91.224412}. These results suggest that dilution of the Co network may also influence the low-energy excitations in BCTO. 
The energy separation estimated from the Schottky fit varies linearly with the applied magnetic field, consistent with the field-induced splitting of the low-lying magnetic levels. 
The magnetic-field dependence is evident from the specific heat measurements; however, its nature below the magnetic transition temperature remains unclear at present.\\

The observation of successive magnetic phase transitions in honeycomb magnets is not uncommon and such transitions have been reported in other Co-based antiferromagnets, including triangular magnets \ce{Ba3CoNb2O9}, \ce{Sr3CoTa2O9}, where they have been attributed to weak easy-axis anisotropy~\cite{PhysRevB.90.014403, PhysRevB.107.174419}. Similarly, a honeycomb magnet \ce{K2CoTe2O6} also exhibits two magnetic transitions at 12.3 K and 4.1 K where the high-temperature anomaly becomes less pronounced with increasing K disorder~\cite{PhysRevB.108.174432}. In BCTO, site dilution of the honeycomb network may influence the onset of magnetic ordering through  modification of exchange pathways. The microscopic origin of these anomalies is not clear at present. 

Table~\ref{Table_3} represents a comparison of magnetic properties of some of the selected Co-based magnets. A notable feature of BCTO is that the effective moment obtained from the high-temperature Curie-Weiss fit  $\mu_{\mathrm {eff}}=4.94(1) ~\mu_B$ is comparable to those of other magnets. Most of the honeycomb magnets listed in Table \ref{Table_3} exhibit magnetic ordering at temperatures ranging from 4.1 K to 27 K, whereas both anomalies in BCTO occur in the sub-kelvin regime. 
The suppressed magnetic ordering temperature in BCTO may be attributed to the low-dimensionality, unavoidable disorder, reduced connectivity, and the possible effects of further-nearest-neighbor exchange interactions in the honeycomb lattice.

\section{Conclusion}
In summary, we have synthesized the polycrystalline sample of \ce{Ba8CoTa6O24} using  high-temperature solid-state reaction route and examined its ground state properties using thermodynamic measurements and $\mu$SR spectroscopy.
The Co site forms a honeycomb lattice in the crystallographic \(ab\) plane. The unavoidable partial occupation of this site by Co gives rise to a magnetically diluted network. 
Magnetic measurements reveal dominant antiferromagnetic interactions among Co$^{2+}$ moments. The enhanced effective moment of 4.94(1)~$\mu_{\rm B}$ estimated from the high-temperature Curie-Weiss fit reflects the presence of the unquenched orbital contribution of octahedrally coordinated Co$^{2+}$. The reduction in the effective magnetic moment to 3.48(2)~$\mu_{\rm B}$ at low temperatures may arise from the thermal depopulation of excited spin--orbit-split crystal electric field states of Co$^{2+}$ ions. The ZFC and FC exhibit no discernible bifurcation, suggesting the absence of spin-glass behavior down to at least 1.9 K.

The specific heat at zero field shows a weak anomaly at \(T_{\rm N1}\simeq 0.79 \) K followed by a pronounced $\lambda$-type anomaly at $T_{\mathrm{N2}} \simeq 0.29$~K,  suggesting long-range magnetic order. Below \(T_{\rm N2}\), the magnetic specific heat follows a nearly linear temperature dependence \(C_m \propto T^{1.06}\), possibly related to magnetic site dilution in the Co honeycomb lattice.  
The zero-field \(\mu\)SR relaxation rate becomes nearly temperature-independent below about 20 K. At 2 K, the LF-$\mu$SR relaxation rate gradually decreases with increasing longitudinal field but retains a finite value up to the highest applied field. Reduced connectivity within the Co honeycomb layers, unavoidable disorder, and possible further nearest-neighbor exchange interactions contribute to the observed collective magnetic phenomena. Further microscopic studies on single crystals are desirable to gain deeper insights into the ground-state properties of the honeycomb lattice.

\section*{Acknowledgements}
 P.K. acknowledges funding from the Anusandhan National Research Foundation (ANRF), Department of Science and Technology, India, through research grants. The work at SKKU was supported by the National Research Foundation (NRF) of Korea (Grant no. RS-2023-00209121, 2020R1A5A1016518).
 \section*{Data availability}
 The data that support the findings of the current study are available from the corresponding author upon reasonable request.

\bibliography{BCTO}

\end{document}